\documentclass[sigplan,10pt]{acmart}
\renewcommand\footnotetextcopyrightpermission[1]{}
\setcopyright{none}                    %

\usepackage{amsmath}
\usepackage{algorithm}
\usepackage{algpseudocode}
\usepackage{filecontents}
\usepackage{hyperref}
\usepackage{pifont}
\usepackage{tikz}
\usepackage{subcaption}
\usepackage{booktabs}
\usepackage{makecell}
\usepackage{multirow}
\usepackage{enumitem} %

\definecolor{fig2red}{HTML}{FF5050}
\definecolor{fig2purple}{HTML}{A02B93}
\newcommand*\circledr[1]{%
  \tikz[baseline=(char.base)]{
    \node[shape=circle,fill=fig2red,text=white,inner sep=0pt,minimum size=1em] (char) {#1};
  }%
}
\newcommand*\circledp[1]{%
  \tikz[baseline=(char.base)]{
    \node[shape=circle,fill=fig2purple,text=white,inner sep=0pt,minimum size=1em] (char) {#1};
  }%
}
\newcommand{\sys}{{TraCT}}
\newcommand{\swpc}{{CICL}}
\usepackage[normalem]{ulem}
\usepackage[most]{tcolorbox}
\usepackage{todonotes}
\usepackage{xcolor}

\newtcolorbox{commentbox}{
  colback=yellow!10,
  colframe=red!60!black,
  boxrule=0.5pt,
  arc=2pt,
  left=4pt,
  right=4pt,
  top=4pt,
  bottom=4pt,
  fonttitle=\bfseries,
  title=Comment
}

\usepackage{hyperref}
\usepackage{graphicx}
\usepackage{kotex}

\DeclareGraphicsExtensions{.pdf,.png,.jpg}

\usepackage{xspace}
\usepackage{newtxmath}
\usepackage{colortbl}
\usepackage[normalem]{ulem}
\usepackage{soul}
\usepackage{comment}
\usepackage{enumitem}

\usepackage{multirow}
\usepackage{multicol}
\usepackage{arydshln}
\usepackage{adjustbox}
\usepackage{blkarray, bigstrut} %
\usepackage{booktabs}

\usepackage{makecell}    
\usepackage{array}       
\newcolumntype{C}[1]{>{\centering\arraybackslash}m{#1}}
\usepackage{adjustbox}   

\definecolor{cJune}{HTML}{1B7F4B}    %

      \newcommand\cjr[1]{}      \newcommand\djr[1]{}
   \newcommand\cyhmin[1]{}   \newcommand\dyhmin[1]{}
\begin{document}

\date{}

\title{{\sys}: Disaggregated LLM Serving with\\CXL Shared Memory KV Cache at Rack Scale}

\author{Dongha Yoon}
\authornote{This work was done during the authors' internships at
SK Hynix America, while they were students at Virginia Tech.}
\affiliation{%
  \institution{SK Hynix America}
  \city{San Jose}
  \country{USA}
}

\author{Junesoo Kang}
\authornotemark[1]
\affiliation{%
  \institution{SK Hynix America}
  \city{San Jose}
  \country{USA}
}

\author{Younghoon Min}
\affiliation{%
  \institution{SK Hynix America}
  \city{San Jose}
  \country{USA}
}

\author{Hoshik Kim}
\affiliation{%
  \institution{SK Hynix America}
  \city{San Jose}
  \country{USA}
}

\author{Sam H. Noh}
\affiliation{%
  \institution{Virginia Tech}
  \city{Blacksburg}
  \country{USA}
}

\author{Jongryool Kim}
\affiliation{%
  \institution{SK Hynix America}
  \city{San Jose}
  \country{USA}
}

\begin{abstract}
Disaggregated LLM serving improves resource efficiency by separating prefill and decode, but requires transferring key/value (KV) cache tensors between workers, typically through the network stack. CXL shared memory can eliminate this transfer while enabling rack-scale prefix reuse, but current devices lack cross-host atomics and cache coherence. We present \textbf{\sys}, a rack-scale LLM serving system that unifies KV cache handoff and prefix reuse in CXL shared memory. {\sys} provides a two-tiered lock for inter-node mutual exclusion, a software-managed visibility protocol for non-coherent memory, and a shared object directory for pointer-free data structures. Implemented as a general-purpose CXL shared memory library and a vLLM external KV cache plugin, {\sys} achieves 2.6$\times$ lower average TTFT, 3.0$\times$ lower P99 TTFT, and 1.9$\times$ higher goodput than LMCache at 100 concurrent sessions on a 1P1D ShareGPT workload.
On an agentic workload with 16 concurrent sessions in a 2P2D setup, {\sys} delivers 1.4$\times$ the request throughput of MooncakeStore, while reducing mean TTFT by a factor of 3.1.
These results demonstrate that CXL shared memory is an efficient substrate for rack-scale KV cache sharing.

\end{abstract}

\maketitle
\pagestyle{plain}

\vspace{-0.4cm}
\section{Introduction}
\label{sec:intro}

Large language models (LLMs) continue to grow in scale and capability, driving rapid deployment across industry and research. 
To improve utilization and reduce cost, modern LLM serving systems are increasingly adopting disaggregated architectures that separate the compute-intensive prefill phase from the latency-critical decode phase. 
Systems such as DistServe~\cite{distserve.osdi24}, Splitwise~\cite{splitwise.isca24}, Preble~\cite{preble.iclr25}, and NVIDIA’s Dynamo~\cite{dynamo.github} show that decoupling these phases enables independent scaling and improved throughput. 
However, this architectural shift introduces a new bottleneck, that is, the movement of key/value (KV) cache tensors. 
As model sizes and context lengths increase, the volume of KV cache data exchanged between prefill and decode workers grows to hundreds of megabytes per request, making KV cache transfer a dominant factor in both request latency and peak system throughput~\cite{splitwise.isca24, distserve.osdi24}.

Today, disaggregated serving stacks overwhelmingly rely on network-based KV cache transfers, commonly using RDMA (e.g., UCX, NIXL~\cite{shamis2015ucx, nixl.github}).
Even when prefix reuse is high, %
prefix reuse at the prefill worker does not by itself eliminate the subsequent KV cache handoff to the decode worker, which 
can add transfer latency and queueing.
Prefix-aware caching systems such as LMCache~\cite{lmcache.arxiv25} and Mooncake~\cite{mooncake.fast25} improve reuse,
but still route all KV cache traffic across the network, leaving network serialization and congestion as persistent performance limitations.

Meanwhile, Compute Express Link (CXL)~\cite{cxl-spec.web} has emerged as a promising substrate for rack-scale systems. 
CXL Type-3 devices provide large, byte-addressable memory pools that multiple hosts may map concurrently using load/store semantics, without involving the network stack. 
This raises a natural question: Can CXL shared memory replace RDMA as the transport substrate for disaggregated LLM serving, eliminating the network hop entirely?

Using CXL to directly publish and consume KV cache blocks across nodes could fundamentally change the performance and cost profile of LLM inference. Prefill workers could write KV cache blocks into shared memory via GPU--CXL DMA, and decode workers could read them back with no NIC involvement, no host-to-host copies, and no network-induced variability.

We present \textbf{{\sys}}, a rack-scale LLM serving system that uses CXL shared memory as both (1) a network-free KV cache transfer substrate and (2) a rack-scale prefix-aware KV cache. {\sys} tightly couples KV cache \emph{\textbf{Tra}}nsfer and prefix-aware \emph{\textbf{C}}aching \emph{\textbf{T}}ogether, enabling prefill and decode workers across the rack to communicate through a unified CXL memory pathway. {\sys} removes the RDMA hop entirely: GPUs write missed KV cache blocks directly into CXL memory and fetch reusable KV cache blocks back through direct GPU--CXL DMA.

Building {\sys}, however, is not straightforward.
Current CXL devices provide no cross-node atomic operations, do not guarantee coherence across the full device capacity, and expose only raw byte-addressable memory. 
As a result, even simple operations such as updating metadata, coordinating access, and ensuring visibility require careful software design.
To this end, {\sys} addresses three fundamental challenges imposed by today's CXL hardware, providing effective solutions for each.

\vspace{-0.2cm}
\begin{enumerate}[noitemsep,topsep=6pt,parsep=0pt,partopsep=0pt, leftmargin=*]
    \item \textbf{Inter-node mutual exclusion without hardware atomics.}
    CXL Type-3 devices lack cross-node atomic instructions. To resolve this challenge, we introduce a two-tiered software lock mechanism that bounds contention and supports predictable lock acquisition.
    
    \item \textbf{Correct (meta)data visibility on non-coherent shared memory.}
    Current CXL Type-3 devices expose limited or no hardware cache-coherent memory capacity~\cite{tigon.osdi25, memorysharingwithcxl.arxiv}.
    Without cross-node coherence, even mutually exclusive writers may expose stale metadata.
    We show that to guarantee cross-node coherence in a non-coherent shared memory setting, three conditions need to be met.
    We implement {\sys} to satisfy these conditions, and 
    quantify the associated lock management overhead.

    \item \textbf{Shared-memory data structures without shared pointers.}
As hosts may map a shared CXL device at different virtual base addresses, absolute virtual pointers are not portable across nodes.
To resolve this, we encode
inter-object references as offsets from the base of the shared memory region rather than as raw pointers.
Each host can then reconstruct a valid local pointer by adding the offset to its local base address.
This enables shared data structures to be created once in CXL memory and safely traversed by any host.
\end{enumerate}

We implement {\sys} as a KV cache plugin for Dynamo--vLLM~\cite{dynamo.github,vllm.github} and compare it with NIXL/UCX, LMCache, and MooncakeStore on conversational and agentic workloads. At 100 concurrent sessions on 1P1D ShareGPT, {\sys} achieves 1.9$\times$ LMCache's goodput while reducing mean and P99 TTFT by 2.6$\times$ and 3.0$\times$, respectively. On a 2P2D agentic workload, it achieves 1.4$\times$ MooncakeStore's throughput and reduces mean TTFT by up to 3.1$\times$.

\vspace{-0.4cm}
\section{Background and Motivation}
\label{sec:background}

\subsection{CXL Shared Memory}
Compute Express Link (CXL) is a PCIe-based interconnect that enables hosts to access device-attached memory as a byte-addressable region.
In current systems, CXL Type-3 devices typically expose memory as a DAX (Direct Access) region, allowing applications to access it with ordinary load/store instructions and DMA rather than through the block I/O stack~\cite{linux-dax-cxl.kernel}.

Recent work has explored CXL memory both as a capacity tier and as a rack-scale shared-memory substrate~\cite{pond.asplos23, tpp.asplos23, memstrata.osdi24, nomad.osdi24, colloid.sosp24, soaralto.osdi25, cxlshm.sosp23, tigon.osdi25, cMPI.sc25, beluga.sigmod26, oasis.sosp25}.
For a single host, CXL memory resembles local DRAM.
Across multiple hosts, however, current Type-3 devices provide neither cross-node atomic operations nor full-device cache coherence; any coherence support, when present, is typically limited to small device-specific regions~\cite{tigon.osdi25, memorysharingwithcxl.arxiv, rethinkingaddrspace.hcds25, federatedcoherence.arxiv}.
As a result, software must explicitly manage synchronization, visibility, cacheline flushing, and ordering when sharing CXL memory across nodes~\cite{cxlshm.sosp23, tigon.osdi25}.

Despite these limitations, CXL shared memory is attractive for rack-scale systems because it enables load/store and DMA access without traversing the network stack, avoids NIC-mediated copies, and allows multiple hosts to access the same physical memory region concurrently.
{\sys} exploits this opportunity by using CXL shared memory as both an inter-node KV cache transfer substrate and a rack-scale KV cache, while addressing the associated synchronization and coherence challenges.

\vspace{-0.2cm}
\subsection{LLM Inference}
Modern LLMs are typically decoder-only transformers that generate tokens autoregressively.
Inference proceeds in two phases, \textit{prefill} and \textit{decode}, which differ markedly in their resource demands.

\noindent\textbf{Prefill.}
During prefill, the full prompt of length $N$ is processed in one forward pass, requiring attention over all $N$ tokens.
This phase is compute-intensive and highly batchable.
It also produces the initial key/value (KV) cache for the request.
Accordingly, time-to-first-token (TTFT) is largely determined by prefill latency.

\noindent\textbf{Decode.}
After prefill, inference enters token-by-token decoding.
Each step computes attention for the newly generated token over all previously cached KV cache tensors.
Compared with prefill, decode is less compute-intensive but increasingly memory-bound as the KV cache grows.
Its key performance metric is inter-token latency (ITL), which determines perceived responsiveness.

\noindent\textbf{KV cache.}
The KV cache stores per-layer key and value tensors so that decode can reuse prior activations instead of recomputing them.
Its size grows linearly with sequence length and model size, quickly becoming a dominant memory consumer.
This makes KV cache management central to LLM serving efficiency and motivates systems that reduce KV cache recomputation, improve reuse, or place KV cache state across multiple memory tiers and nodes~\cite{cacheblend.eurosys25, mooncake.fast25, lmcache.arxiv25, dynamo.github}.

\raggedbottom
\subsection{KV Cache 
and Disaggregated LLM Serving}
KV cache management is closely tied to serving architecture.
Within a single node, inference engines such as vLLM and SGLang optimize GPU-resident KV cache management through techniques such as block-based management and prefix sharing~\cite{vllm.github, sglang.nips24, pagedattention.sosp23}.

At larger scale, recent systems disaggregate prefill and decode across different workers or clusters~\cite{splitwise.isca24, distserve.osdi24, preble.iclr25, dynamo.github}.
This improves modularity and resource utilization by scaling the compute-heavy and latency-sensitive phases independently.
However, it also places KV cache transfer on the critical path: KV cache blocks generated during prefill must be delivered to decode workers for every request.
Current systems typically perform this transfer over RDMA or related network paths, making performance sensitive to NIC bandwidth, serialization overheads, extra memory copies, and network contention.

Recent systems such as LMCache and Mooncake further extend KV cache management across servers and storage tiers~\cite{lmcache.arxiv25, mooncake.fast25}.
However, they still rely on network-based KV cache movement for cross-node reuse.
This work instead explores CXL shared memory as a rack-scale substrate that allows all participating hosts and GPUs to access shared KV cache state directly through load/store and DMA.
Doing so removes the network hop from KV cache reuse and transfer, but introduces new software challenges in synchronization, coherence, and shared-memory data management.
{\sys} addresses these challenges, as described in Section~\ref{sec:design}.

\vspace{-0.3cm}
\section{{\sys}: Challenges and Overview}
\label{sec:overview}

{\sys} is a rack-scale LLM serving system that uses CXL shared memory as both a KV cache transfer substrate and a rack-scale prefix-aware KV cache. 
Instead of transporting KV cache tensors between prefill and decoding workers through the network stack, {\sys} allows workers across nodes to 
communicate through a shared CXL memory region using load/store operations and GPU--CXL DMA. 
This eliminates the NIC queues, host-to-host memory copies, and network serialization overhead present in RDMA-based designs.

At a high level, {\sys} exposes a shared, byte-addressable CXL memory region that is simultaneously accessible by multiple LLM servers and their GPUs.
Prefill workers publish KV cache blocks into this shared region and decoding workers retrieve them directly into GPU memory. 
The same region also serves as a rack-scale prefix-aware KV cache that allows workers to reuse KV cache blocks computed by other nodes.
However, building shared data structures on CXL Type-3 devices introduces several challenges.
We discuss these challenges in Section~\ref{des:challenge} and subsequently present an overview of {\sys}.

\vspace{-0.3cm}
\subsection{Challenges}
\label{des:challenge}

In CXL memory-based multi-node disaggregated LLM serving systems, CXL memory expanders expose only raw byte-addressable memory that is shared among the nodes and do not provide cross-node atomic operations or full-device cache coherence. 
Consequently, even basic tasks such as coordinating metadata updates or ensuring visibility of shared state that resides in CXL memory must be implemented entirely in software.
Thus, any system needing coordination among the nodes in the disaggregated system must address the following three challenges.

\noindent\textbf{Challenge 1 (C1): Mutual exclusion without cross-node atomics.}
Mutual exclusion is a fundamental requirement in a shared memory system as nodes concurrently update shared metadata.
While classical mutual exclusion relies on atomic read-modify-write instructions (test-and-set, compare-and-swap), CXL Type-3 does not provide such instructions across hosts.
Thus, the challenge is to design a software-only mutual exclusion mechanism for CXL shared memory.

\noindent\textbf{Challenge 2 (C2): Data visibility on non-coherent memory.}
Currently, some CXL Type-3 devices expose limited hardware cache-coherent memory capacity~\cite{cxlshm.sosp23,tigon.osdi25}, while some do not provide any such capacity~\cite{cMPI.sc25}.
This limitation is not merely an artifact of first-generation hardware: recent analyses show that hardware coherence at the scale of multi-terabyte CXL memory is fundamentally impractical due to snoop-filter size, power constraints, and cross-host coherence traffic~\cite{tigon.osdi25,memorysharingwithcxl.arxiv, federatedcoherence.arxiv, rethinkingaddrspace.hcds25}.
Though cost is the main driving factor for the range of support, we can envision commercial products will come with a wide variety of support.

Without (or with limited) hardware cache coherence, writes performed by one node may not become immediately visible to others.
Even with mutual exclusion, two visibility hazards remain.
First, a write-back hazard arises when modified data lingers in the writer's private cache, causing remote nodes to observe a stale value in CXL memory.
Second, a stale-read hazard arises when a reader retains a cached copy of a value that another node has already overwritten and flushed, causing the reader to observe obsolete data despite the newer value already residing in the device.

Beyond these two hazards lies a more fundamental problem: write-write conflicts.
If two nodes load the same 64-byte cacheline into their private CPU caches, modify disjoint words within that cacheline, and then flush their copies to the device, the later flush silently overwrites the entire cacheline, including the earlier update.
This is not a race in the classical sense, since the two writes target different memory locations, yet one update can still silently destroy the other.
Thus, the next core challenge is to guarantee correct data visibility and update preservation on non-coherent CXL memory and do so in an efficient manner.

\begin{figure}[t!]
    \centering
    \includegraphics[width=\columnwidth]{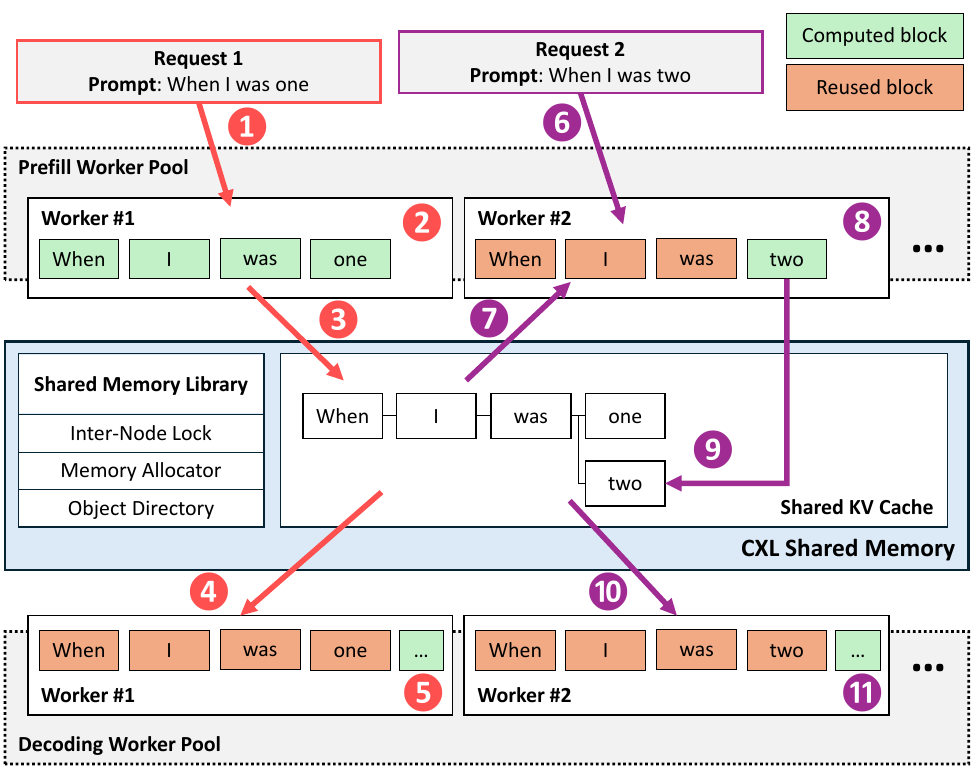}
    \caption{{\sys} architecture overview.
    }
    \label{fig:des-overview}
\end{figure}

\begin{table*}[t]
\centering
\caption{Shared metadata structures in {\sys}.
}
\vspace{-0.4cm}
\label{tab:shared-metadata}
\small
\setlength{\tabcolsep}{4pt}
{\footnotesize

\hfill$^*$ TTL: Two-Tiered Lock~(\S\ref{sec:mutual-exclusion})\hspace{1.5em}
\\
\hfill$^\dagger$ CICL: Context-Isolated Cacheline~(\S\ref{sec:cache-coherence})
}\begin{tabular}{clcclc}
\toprule
\textbf{Structure} & \textbf{Fields} & \textbf{Size} &
\textbf{Unit (Cacheline)} & \textbf{Protection} & \textbf{Writer}\\
\midrule
\multirow{4}{*}{\makecell[c]{Global lock \\ (\S\ref{sec:mutual-exclusion})}}
 & \texttt{req[n]}
   & 64~B & 1 per node 
   & $^\dagger${\swpc} & Node $n$ \\
 & \texttt{granted[n]}
   & 64~B & 1 per node 
   & {\swpc} & Lock manager \\
 & Allocated bitmap
   & 64~B & 1 per group 
   & {\swpc}{+}$^*$TTL & Lock holder \\
 & Group metadata (base index, epoch, magic)
   & 16~B & 1 per group 
   & {\swpc}{+}TTL & Lock holder \\
\midrule
\makecell[c]{Allocator \\ (\S\ref{sec:shared-object-store})}
 & \makecell[l]{Bitmap words \\ (1~bit/4~KB page, 2~MB chunk, configurable)}
   & 64~B & 1 per chunk 
   & {\swpc}{+}TTL & Lock holder \\
\midrule
\multirow{2}{*}{\makecell[c]{Object directory \\ (\S\ref{sec:shared-object-store})}}
 & Hash table size, lock pointer array
   & 40~B & 1 
   & Read-only & Initializer \\
 & Hash entry
   & 24~B & 1 per entry 
   & {\swpc}{+}TTL & Lock holder \\
\midrule
\multirow{2}{*}{\makecell[c]{Prefix cache index \\ (\S\ref{sec:kv-cache})}}
 & Config, lock/hash/eviction list head offsets
   & 64~B & 1 
   & Read-only & Initializer \\
 & Runtime cache capacity status
   & 16~B & 1 
   & {\swpc}{+}TTL & Lock holder \\
\midrule
\multirow{3}{*}{\makecell[c]{KV cache entry \\ (\S\ref{sec:kv-cache})}}
 & Hash key, KV block DAX offset, lock pointer
   & 24~B & 1 per entry 
   & Read-only & Initializer \\
 & State, refcount, eviction counters
   & 40~B & 1 per entry 
   & {\swpc}{+}TTL & Lock holder \\
 & Eviction list entry
   & 24~B & 1 per entry 
   & {\swpc}{+}TTL & Lock holder \\
\bottomrule
\vspace{-0.7cm}
\end{tabular}
\end{table*}

\noindent\textbf{Challenge 3 (C3): Shared object management and pointer portability.}
While the CXL memory is shared, every process running on each node does so in an independent context.
In particular, raw virtual pointers cannot be shared across %
processes.
An address that is valid on one node may be unmapped or may refer to an unrelated location on another node.
As a result, conventional pointer-based data structures cannot be placed directly in CXL shared memory, even though the memory itself is physically shared.

Thus, the third challenge is to support shared data structures whose internal references remain valid across all nodes despite differences in virtual address mappings.
That is, any node must be able to locate and traverse shared objects without assuming a common virtual address space or fixed virtual base for the CXL device.

\subsection{{\sys} Overview}
Figure~\ref{fig:des-overview} illustrates the architecture of {\sys}.
Within each rack, multiple prefill and decoding workers, residing in multiple nodes, connect to a shared CXL Type-3 device.
{\sys} exposes the device capacity as a byte-addressable DAX-mapped region uniformly accessible to all participating nodes, forming a common substrate for shared metadata and KV cache storage.

A shared-memory runtime manages this region through three key primitives.
It provides (1) \textbf{inter-node locks} for mutual exclusion across processes on different nodes without hardware atomic support resolving C1 (details in Section~\ref{sec:mutual-exclusion}), (2) a \textbf{memory allocator} for managing the shared CXL address space, and (3) an \textbf{object directory} for publishing and resolving shared metadata across nodes despite different virtual address mappings to resolve C3 (details in Section~\ref{sec:shared-object-store}).
{\sys} also enforces a software coherence protocol to ensure correct visibility and update ordering to resolve C2 (details in Section~\ref{sec:cache-coherence}) as CXL shared memory lacks full cross-node hardware cache coherence.

Built on top of these primitives, {\sys} implements a shared KV cache that stores both KV cache blocks and prefix-cache metadata in CXL memory, enabling both inter-node KV cache transfer and rack-scale prefix reuse (Section~\ref{sec:kv-cache}).
The end-to-end inference flow operates over this shared-memory substrate as follows.
When a request arrives~(\circledr{1}), a prefill worker processes the prompt and generates KV cache blocks~(\circledr{2}).
These blocks are written into the shared CXL region via GPU--CXL DMA~(\circledr{3}).
A decoding worker then fetches the blocks directly from CXL memory into GPU memory and performs token generation~(\circledr{4}, \circledr{5}).

When a later request shares a prompt prefix with an earlier one~(\circledp{6}), the prefill worker consults the shared prefix cache, copies matching KV cache blocks from CXL memory into GPU memory~(\circledp{7}), and computes only the missing blocks, which are appended to the shared cache~(\circledp{8}, \circledp{9}).
The decoding worker then fetches the full KV cache set~(\circledp{10}) and generates output tokens~(\circledp{11}).
{\sys} thus unifies inter-node KV cache transfer and prefix-aware caching in a single shared-memory data path.

\vspace{-0.3cm}
\section{{\sys} Design}
\label{sec:design}

\subsection{Shared Data Structures}
\label{sec:shared-data-structures}
{\sys} places a set of shared data structures in CXL shared memory to coordinate KV cache management and transfer across nodes.
Table~\ref{tab:shared-metadata} summarizes these structures, which fall into five functional categories described in the following sections.
The global lock~(\S\ref{sec:mutual-exclusion}) provides mutual exclusion across nodes without hardware support.
The allocator and object directory~(\S\ref{sec:shared-object-store}) manage the CXL address space and support rack-wide object and memory sharing.
The prefix-cache index and KV cache entries~(\S\ref{sec:kv-cache}) maintain the rack-wide KV cache metadata for prefix reuse.

A detailed understanding of every structure is not required here, although some appear in the discussions that follow.
Explanations of the four rightmost columns of the table are also deferred to later.

\vspace{-0.3cm}
\subsection{Ensuring Mutually Exclusive Access}
\label{sec:mutual-exclusion}

To address challenge~C1, {\sys} must provide mutual exclusion over CXL shared memory using only load, store, and cacheline flush instructions.
Existing CXL shared memory systems address this in one of three ways, each with significant drawbacks.
First, some systems rely on a small device-specific coherent region
or hardware support for cross-host atomic operations~\cite{cxlshm.sosp23,tigon.osdi25, megalon.osdi26}.
This simplifies lock implementation, but the coherent region is limited in size and not guaranteed across devices or generations.
Second, systems such as cMPI~\cite{cMPI.sc25} avoid locks entirely by using an $N \times N$ matrix of producer--consumer queues for $N$ participants.
This provides deterministic communication paths but requires $O(N^2)$ memory and forces each participant to scan $N$ queues, making CPU cost grow with the number of nodes.
Third, systems such as Beluga~\cite{beluga.sigmod26} delegate metadata operations to a centralized server through CXL shared memory RPC.
This avoids network-based RPC but places metadata execution at the server.
{\sys} instead separates lock management from metadata execution.
It provides an acquire/release interface for client-side critical sections without requiring metadata operations to be expressed as server-side RPC handlers.

We design a mutual exclusion mechanism for CXL shared memory with three key properties.
First, it uses only load, store, and cacheline flush instructions, avoiding hardware atomics and cross-node coherence.
Second, for each fixed-size lock group, the shared lock-state footprint and the number of cacheline flushes per polling iteration are $O(N)$, where $N$ is the number of participating nodes.
Third, it offers a general-purpose acquire/release interface for arbitrary critical sections, enabling higher-level components such as the prefix cache and memory allocator to use it directly.
These properties are enabled by a two-tiered software synchronization mechanism that we now describe.

\begin{figure}[t]
    \centering
    \centering
    \includegraphics[width=0.8\linewidth, height=5cm]{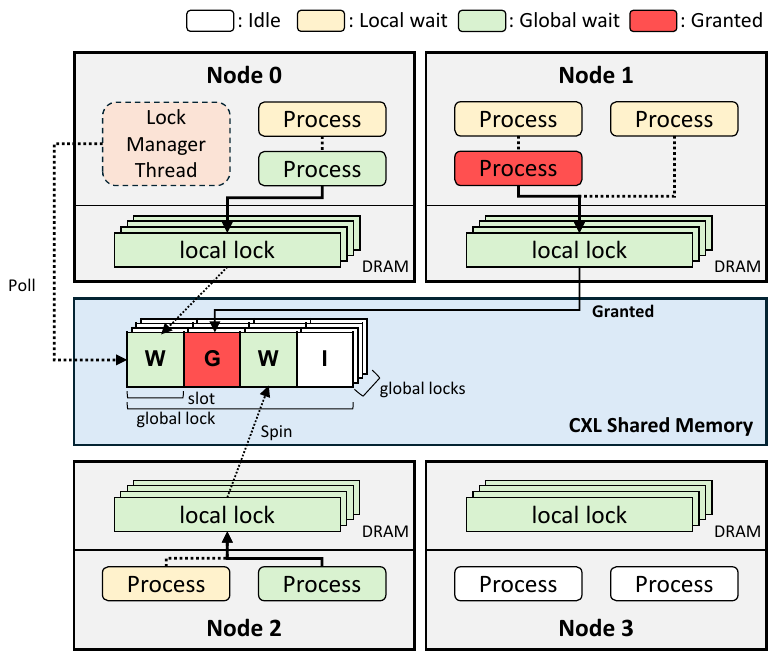}
        
    \caption{
    {\sys} two-tier lock design, with a 4-node example.
    }
    \label{fig:des-two-tier-lock-overview}
    \vspace{-0.5cm}
\end{figure}

\noindent\textbf{Two-tiered lock design.}
To avoid tracking individual processes in the global protocol, {\sys} uses a two-tiered locking design, as shown in Figure~\ref{fig:des-two-tier-lock-overview}.
For each logical lock identifier, each node maintains a 
DRAM-resident 
\textit{local\_lock}, shared by its local processes and paired with the corresponding CXL-resident \textit{global\_lock}.
A process must acquire the \textit{local\_lock} before requesting the \textit{global\_lock} and retain it until the \textit{global\_lock} release completes.
This hierarchy follows the principle of hierarchical NUMA locks~\cite{cohort.ppopp12, hmcs.ppopp15, hmcst.ppopp17}, with global coordination implemented for non-coherent CXL shared memory.

\noindent\textbf{Local lock (intra-node serialization).}
The \textit{local\_lock} is a conventional process-shared mutex in host DRAM, where hardware cache coherence supports synchronization among local processes.
For each logical lock, it allows at most one process per node to participate in the \textit{global\_lock} at a time.
The global lock manager therefore tracks per-node request state rather than individual processes, keeping intra-node contention local.

\noindent\textbf{Global lock (inter-node mutual exclusion).}
The \textit{global\_lock} provides mutual exclusion across nodes over non-coherent CXL shared memory.
As current CXL Type-3 devices provide neither cross-node atomics nor full-device coherence, the lock must be implemented using only ordinary loads, stores, and cacheline flushes.
To this end, conceptually, each node would own a dedicated state slot in CXL shared memory, and the lock manager thread would grant ownership by polling these slots in round-robin order.
To acquire the lock, as depicted in Figure~\ref{fig:des-two-tier-lock-overview}, a node writes its slot to \textsc{Waiting}~(W) and spins until the manager changes the state to \textsc{Granted}~(G).
To release the lock, it writes the slot back to \textsc{Idle}~(I).
This design keeps the protocol simple while ensuring that lock ownership is coordinated entirely through shared memory.

\noindent\textbf{Compressing and batching lock management.}
In {\sys}, the simple protocol described above is further optimized by introducing
a lock group abstraction that manages 512 logical locks within a single shared structure.
For each node, a group maintains
two cacheline-sized bitmaps: \texttt{req},
written by the node's requesters,
and \texttt{granted},
written by the lock manager.
Each bit corresponds to one logical lock, and a lock handle identifies its group and bit position.

After acquiring the corresponding \textit{local\_lock}, a process sets its request bit and waits until the manager sets the matching grant bit.
To release the lock, the process clears its request bit and waits until the manager clears the grant bit before releasing the \textit{local\_lock}.
The acknowledgement prevents a subsequent acquisition from mistaking the previous grant for a new one.

The manager processes each group in two passes.
The release pass clears grant bits whose corresponding request bits have been cleared.
The grant pass identifies allocated locks that are not currently held and assigns them to requesting nodes in round-robin order.
Each newly granted lock is removed from the available set before the manager considers the next node, ensuring that a lock is granted to at most one node. %
The starting node rotates between polling iterations.

The grouped representation requires only $(2 + 2N)$ cachelines for $N$ nodes: one for group metadata, one for the allocation bitmap, and two per node for the request and grant bitmaps.
It also allows the manager to process lock states in bulk using bitmap operations.
{\sys} uses Intel AVX-512 instructions to process all 512 bits in each bitmap simultaneously.
Thus, for each fixed-size group, both the lock-state footprint and the number of cache-line flushes per polling iteration scale as $O(N)$.

\vspace{-0.25cm}
\subsection{Cache Coherence}
\label{sec:cache-coherence}
As discussed in Challenge C2 in Section~\ref{des:challenge}, CXL Type-3 devices provide little or no cross-host cache coherence.
As a result, in a shared memory setting without global hardware coherence, a write issued by one host may remain in that host's private CPU cache until it is explicitly or implicitly evicted, and therefore may not become visible to other hosts in a timely manner.
Likewise, a reader may continue to observe a stale locally cached copy indefinitely.
To provide software-managed coherence for shared (meta)data in this non-coherent CXL setting, we show that three conditions must hold: the $\swpc$ condition, the Flush Protocol (FP), and the Exclusive Writer (XW) condition.
We first describe each condition and then explain how they jointly provide coherence.

\noindent\textbf{{\swpc} Condition.}
Context-Isolated Cacheline, or simply {\swpc}, requires that each cacheline belong to a single logical context, so that independently updated contexts never share a cacheline.
As discussed in Section~\ref{des:challenge}, without hardware coherence, sharing a cacheline across contexts can cause write-write conflicts, where one host's writeback silently overwrites another's.
{\swpc} avoids this by enforcing that each cacheline is written on behalf of at most one context.

Consider, for example, the {\sys} metadata contexts listed in the `Fields' column of Table~\ref{tab:shared-metadata}.
These fields are critical to the correct operation of {\sys} and therefore must remain coherent.
Although some fields are smaller than a cacheline, they are not packed together with other independently updated fields.
Instead, {\sys} aligns each such field to a cacheline boundary using \texttt{\_\_attribute\_\_((aligned(64)))} so that distinct contexts occupy distinct cachelines.
This sacrifices some space for small fields, but the overhead is modest.
In this manner, an application's contexts can, in general, be identified at design time as all shared (meta)data residing in non-coherent CXL shared memory and shared across hosts.

\noindent\textbf{Flush Protocol (FP) Condition.}
To address the write-back and stale-read hazards in Section~\ref{des:challenge}, %
CPU accesses to shared metadata in CXL memory follow
an explicit flush-and-fence discipline.
Writes use a \texttt{flush--fence--update--flush--fence} sequence, while reads use \texttt{flush--fence--read}.
Here, \texttt{update} denotes either a write or a read-modify-write operation.
For writes, the first \texttt{flush--fence} pair removes any stale local copy before the update, and the second pushes the updated cacheline to the device and orders it before subsequent memory accesses.
For reads, \texttt{flush--fence} invalidates any local cached copy so that the following load fetches the latest value from shared memory.

\noindent\textbf{Exclusive Writer (XW) Condition.}
Finally, each {\swpc} context must have a single writer at the time of update.
In the common case, this condition is satisfied by requiring the writer to acquire a lock before modifying shared data.
Readers on all hosts that synchronize through that lock will then observe the updated state only after the writer completes its update and releases the lock.
In {\sys}, this condition is enforced by having the writer acquire the corresponding lock through the two-tiered lock mechanism before modifying shared metadata, as marked `{\swpc}+TTL' in the `Protection' column of Table~\ref{tab:shared-metadata}.

There are, however, exceptions.
For example, Table~\ref{tab:shared-metadata} shows that \texttt{req[n]} and \texttt{granted[n]} are themselves part of the lock implementation and therefore cannot rely on that same lock for protection.
Even so, these fields still satisfy the exclusive-writer requirement because each entry has a unique designated writer, while readers merely poll until a target condition becomes true.
Thus, whether a reader observes the value before or after the write is immaterial to correctness.

We now explain how these three conditions jointly provide software coherence for shared metadata in a non-coherent CXL memory setting.
Assume that CXT1 and CXT2 are shared contexts residing in non-coherent CXL memory and are accessed by hosts H1 and H2.
If H1 and H2 concurrently update different contexts, e.g., CXT1 and CXT2, the {\swpc} condition prevents write-write interference by ensuring that independently updated contexts never share a cacheline.
The FP condition complements this by ensuring visibility: writes are pushed from the writer's cache to the device, and reads discard potentially stale local copies before fetching from shared memory.
However, FP alone does not impose a global order between a concurrent read and write to the same context.
For example, if H1 writes CXT1 while H2 reads it concurrently, H2 may observe either the old or the new value depending on the timing of the two operations.
The XW condition eliminates this ambiguity by ensuring that each context has a single synchronized writer and that accesses to that context are properly serialized through the corresponding synchronization mechanism.
Consequently, once the writer completes its update and releases the synchronization point, subsequent synchronized readers observe the new value in a well-defined order.

\noindent\textbf{Programmability.}
In practice, manually placing \texttt{flush} and \texttt{fence} instructions and explicitly acquiring and releasing locks at every access site is error-prone: a single omission can silently violate visibility or permit a write-write conflict, with neither a compiler warning nor a runtime error.
To address this, {\sys} draws inspiration from the \texttt{std::lock\_guard} idiom in C++.
A \texttt{std::lock\_guard} acquires a mutex in its constructor and releases it in its destructor, thereby bounding the critical section to the enclosing lexical scope without requiring an explicit unlock call.
{\sys} generalizes this pattern with a \texttt{CXL\_lock\_guard} that enforces both the FP and XW conditions within the same lexical scope.
Its constructor acquires the two-tiered lock (XW) and issues a pre-access \texttt{clflush--fence} sequence (FP), while its destructor issues a post-access \texttt{clflush--fence} sequence (FP) and releases the lock (XW).
As the guard object is stack-allocated, the critical section is naturally delimited by the enclosing block, and the compiler guarantees that the destructor executes at scope exit regardless of control flow.
As a result, 
any code that accesses CXL-resident metadata through this guard automatically satisfies FP and XW
without requiring the programmer to reason about individual flush placement or lock pairing.

\vspace{-0.32cm}
\subsection{Shared Object Directory and Memory Allocator}
\label{sec:shared-object-store}
\vspace{-0.13cm}

As discussed in Section~\ref{des:challenge}~C3, nodes do not share a common virtual address space: each node maps the same CXL device at a different virtual base address, so a raw virtual pointer that is valid on one node is meaningless on another.
This creates a fundamental systems challenge for {\sys}: every shared object in CXL memory must remain discoverable and accessible from any node, even though neither object names nor internal references can rely on raw pointers.

{\sys} supports two classes of shared state under this constraint.
The first is a set of shared data structures, such as the prefix-cache index and message passing structures for inter-node KV cache transfer, each spanning only a few cachelines.
The second is the KV cache block payloads themselves, which may range from megabytes to gigabytes depending on the model and block granularity, that are continuously allocated and reclaimed as requests arrive and complete.
Despite their different sizes and lifetimes, both classes of data must be discoverable by any node at any time without out-of-band coordination.
To this end, {\sys} introduces two complementary abstractions: a shared object directory for naming and discovery and a memory allocator for managing the underlying CXL address space.

\begin{figure}[t]
    \centering
    \includegraphics[width=\columnwidth]{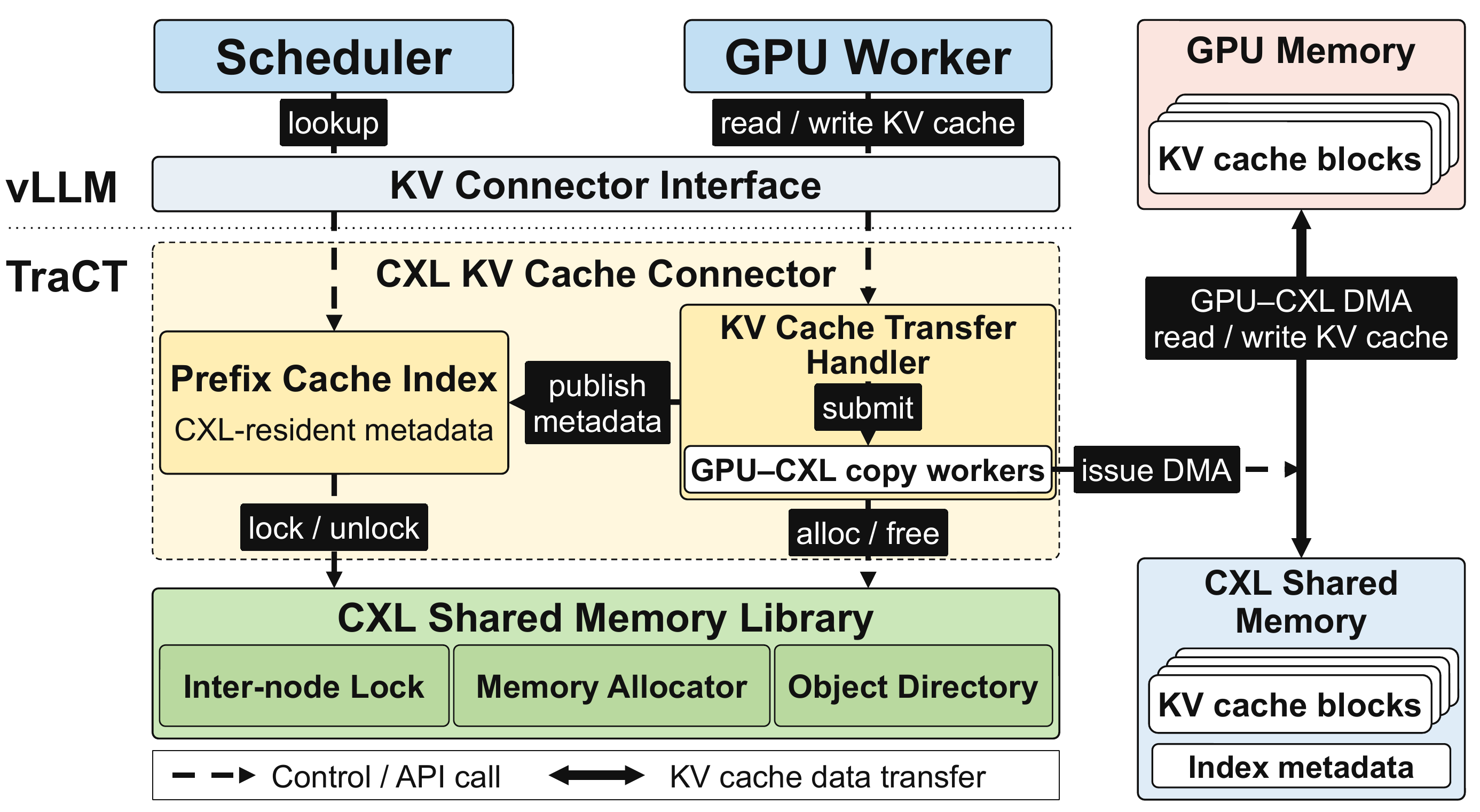}
    \caption{{\sys} software stack.
    }
    \label{fig:des-software-stack}
    \vspace{-0.5cm}
\end{figure}

\noindent\textbf{Shared object directory.}
The shared object directory solves the naming problem.
Rather than attempting to publish every shared object individually, {\sys} exposes only a small set of well-known root objects, for example, the prefix-cache index hash table.
A node first looks up such an object by key in the directory, obtains its DAX offset, and then reconstructs a valid local pointer by adding that offset to its own CXL mapping base.
From that point on, all internal references are expressed as DAX offsets rather than raw virtual pointers, allowing the structure to be traversed correctly from any node regardless of where the device is mapped in that node's address space.

This design confines directory management overhead to the root level while naturally supporting complex hierarchical structures.
For example, in the prefix-index hash table, internal bucket links, chained entries, and eviction-list pointers are all represented as offsets.
As a result, once a node resolves the root object, the entire structure becomes portable and self-contained across nodes.

Beyond pointer portability, this design also improves performance over traditional distributed object stores.
A conventional store such as Redis~\cite{redis.web} operates over the network and passes objects \textit{by value}: to read an object, the client sends a request, and the store serializes and returns a copy.
In contrast, {\sys}'s object directory operates \textit{by reference}: 
an
object lookup returns a DAX offset that points directly into the structure, allowing the caller to access the data in place with neither a network round trip nor a data copy.
This is particularly beneficial for read-heavy workloads such as prefix-cache lookups, where the entire index already resides in shared CXL memory and can be traversed directly.

\noindent\textbf{Memory allocator.}
The memory allocator solves the allocation problem by managing the raw CXL shared memory region from which both metadata,
such as the prefix-cache index entries,
and KV cache payloads are carved out.
As these allocations occur
frequently, 
directly coordinating these fine-grained allocations through shared metadata would create excessive contention.
{\sys}, therefore, adopts a two-tiered allocator that mirrors its two-tiered locking design.

At the global level, a chunk allocator manages a coarse-grained allocation bitmap in CXL shared memory and assigns fixed-size chunks (e.g., 2~MB) to nodes.
At the local level, each node 
uses a heap allocator to allocate metadata objects from the CXL chunk obtained through the shared chunk allocator, with free lists maintained in node-local DRAM.
This allows cacheline-granular 
metadata
allocation and reclamation to proceed locally, without touching 
the shared chunk allocator
on every \texttt{alloc}/\texttt{free} operation.
Inter-node coordination
is thus required only when a node acquires or returns chunks, while routine small object management remains node-local and 
free of inter-node allocator contention.
By contrast, KV cache payloads are allocated and reclaimed directly through the shared chunk allocator.

Together, these mechanisms make CXL shared memory usable as a cross-node heap. 
The shared object directory provides portable naming and discovery, while the allocator provides scalable address space management.
By expressing all internal references as DAX offsets, {\sys} allows both the metadata structures and KV cache payloads to be shared safely across nodes despite the virtual address differences.

\subsection{KV Cache Management}
\label{sec:kv-cache}

\subsubsection{Organization}
Figure~\ref{fig:des-software-stack} shows the {\sys} software stack.
{\sys} is organized as two layers with clearly separated responsibilities.
The lower layer is the \textit{CXL Shared Memory Library}, a general-purpose runtime that manages the raw CXL address space and provides safe cross-node access to shared memory.
It exports three primitives that directly address the challenges in Section~\ref{des:challenge}: an inter-node lock for mutual exclusion, a shared memory allocator for dynamic space management, and an object directory for publishing and resolving shared objects across nodes.
This layer is intentionally application-agnostic.
It provides a reusable substrate for any application that needs coordinated access to a non-coherent CXL shared memory region.

Built on top of this substrate, the upper layer is the \textit{CXL KV Cache Connector}, 
the {\sys}-specific component that integrates with vLLM through its KV cache connector interface.
This layer is responsible for turning shared CXL memory into a rack-wide KV cache transfer and KV cache reuse substrate for LLM inference.
It consists of two components with distinct roles.
The \textit{Prefix Cache Index} forms the KV cache control plane: it tracks which KV cache blocks exist in shared CXL memory, where they are located, and whether they are safe to reuse.
The \textit{KV Cache Transfer Handler} forms the data plane: it moves KV cache blocks between GPU memory and CXL memory through asynchronous GPU--CXL DMA.
These two components are exposed separately to vLLM.
The \textit{Scheduler} interacts with the \textit{Prefix Cache Index} to determine reuse opportunities before dispatch, while the \textit{GPU Worker} interacts with the \textit{KV Cache Transfer Handler} to publish newly generated blocks and fetch reusable ones.

\medskip
\noindent\textbf{Prefix Cache Index.}
The \textit{Prefix Cache Index} is a hash table allocated in CXL shared memory and registered in the object directory under a well-known key, allowing any node to resolve it without out-of-band coordination.
Each entry is keyed by
the token-sequence hash that vLLM uses to identify a KV cache block, which {\sys} takes directly from vLLM,
and stores the metadata needed for rack-wide reuse: the DAX-relative offset of the KV cache payload, eviction metadata, a reference count, and an explicit state.
An entry is in state \textsc{xfer\_in\_progress} while its KV cache payload is being transferred into CXL memory, in \textsc{valid} once the payload is fully published and globally visible, and in \textsc{invalid} after eviction.
This state machine allows the index to serve not only as a lookup structure, but also as an implicit synchronization point between producers and consumers.
A decoding worker or later prefill worker can therefore discover a block through the index and determine, from the entry state alone, whether it is ready to be fetched.

The index is implemented to respect the constraints of non-coherent CXL memory.
Structural mutations such as insertion and eviction are serialized by a single index lock, ensuring mutual exclusion across nodes (C1).
Fields that are updated independently, such as per-entry state, are laid out to satisfy the {\swpc} rule (C2).
All internal references, including hash-chain links and eviction-list pointers, are stored as DAX-relative offsets rather than raw virtual pointers, so the index remains portable across nodes despite different virtual mappings of the CXL region (C3).

\medskip
\noindent\textbf{KV Cache Transfer Handler.}
If the Prefix Cache Index decides what to reuse, the \textit{KV Cache Transfer Handler} is responsible for moving the corresponding data.
It manages all transfers between GPU memory and CXL shared memory through a pool of %
asynchronous 
GPU--CXL copy workers that issue 
CUDA memory-copy calls.
A key design requirement is to avoid unintended staging through host DRAM.
By default, a CUDA transfer between GPU memory and a non-pinned host region may be routed through an internal DRAM bounce buffer, which adds latency and consumes host memory bandwidth.
{\sys} eliminates this overhead by registering KV cache block regions in CXL shared memory with \texttt{cudaHostRegister()}, making them page-locked host memory from CUDA's perspective.
This allows the GPU DMA engine to access the CXL-resident buffers directly over PCIe, enabling true GPU--CXL direct transfers without intermediate copies through host DRAM.

The \textit{KV Cache Transfer Handler} interacts closely with the \textit{Prefix Cache Index}.
When publishing a new KV cache block, it obtains a destination region in CXL memory through the shared allocator and associates that region with a newly created index entry.
When reusing an existing KV cache block, it resolves the payload location through the index and issues a direct GPU fetch from the corresponding CXL-resident buffer.
Thus, the index determines visibility and ownership, while the transfer handler performs the actual data movement.

\begin{figure*}[t]
    \centering
    \begin{minipage}[t]{0.95\textwidth}
        \begin{minipage}[t]{0.33\linewidth}
            \centering
            \includegraphics[width=\linewidth]{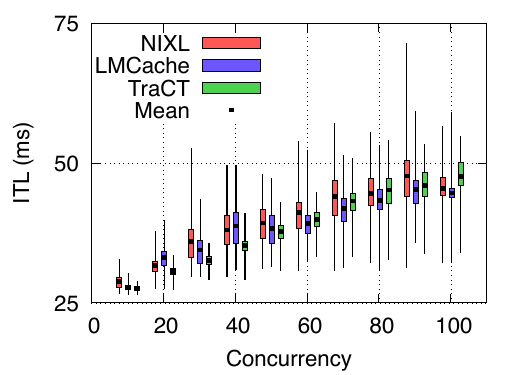}
            \caption{ShareGPT ITL distribution.}
            \label{fig:eval-latency-boxplot-itl}
        \end{minipage}
        \hfill
        \begin{minipage}[t]{0.33\linewidth}
            \centering
            \includegraphics[width=\linewidth]{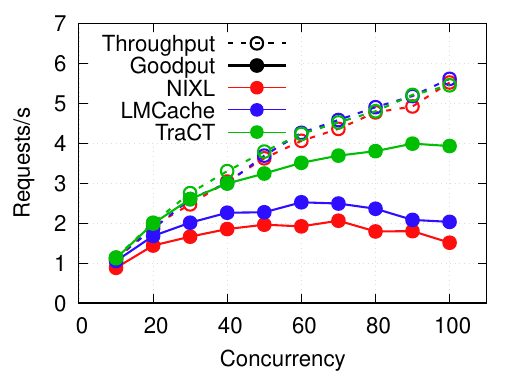}
            \caption{ShareGPT throughput.
            }
            \label{fig:eval-aiperf-thr}
        \end{minipage}
        \hfill
        \begin{minipage}[t]{0.33\linewidth}
            \centering
            \includegraphics[width=\linewidth]{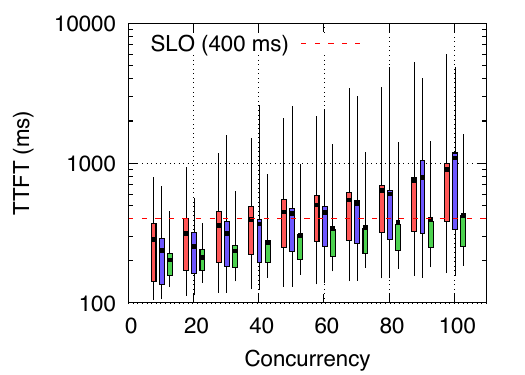}
            \caption{ShareGPT TTFT (log scale).}
            \label{fig:eval-latency-boxplot-ttft}
        \end{minipage}
    \end{minipage}
    \vspace{-0.3cm}
\end{figure*}

\subsubsection{KV Cache Operations and Lifecycle}
{\sys} manages shared KV cache blocks through reuse, publication, and eviction: a block is published into CXL shared memory, reused by later requests, and evicted when space must be reclaimed.

\noindent\textbf{Reuse.}
Before prefill, the \textit{Scheduler} queries the \textit{Prefix Cache Index} using the content hashes of the request's prompt blocks.
For each hit, {\sys} increments the entry's reference count to prevent concurrent eviction and determines the reusable prefix length from the number of consecutive matches.
The \textit{KV Cache Transfer Handler} then fetches the corresponding KV cache blocks from CXL memory into GPU memory.
If an entry is already \textsc{valid}, the block is fetched immediately; if it is still \textsc{xfer\_in\_progress}, the consumer waits until it becomes \textsc{valid}.
Thus, the state transition itself serves as the synchronization signal, with no explicit point-to-point notification.
After the transfer completes, the consumer decrements the reference count.
The same mechanism supports both prefix reuse and prefill-to-decode KV cache transfer.

\noindent\textbf{Publication.}
On a cache miss, a prefill worker generates the missing KV cache blocks and invokes the \textit{KV Cache Transfer Handler} to publish them into shared CXL memory.
For each block, {\sys} allocates a payload region, inserts a corresponding index entry in state \textsc{xfer\_in\_progress}, and issues a GPU--CXL DMA transfer into the allocated region.
After the DMA completes, the entry state advances to \textsc{valid}, which serves as the publication point.
This two-phase process separates reservation from activation, allowing %
workers to observe a consistent view of blocks still being published.

\noindent\textbf{Eviction.}
When usage approaches a configured threshold, {\sys} evicts entries according to a replacement policy, LRU by default.
Only entries with reference count zero are eligible.
Under the index lock, the evictor marks the victim \textsc{invalid}, removes it from the hash table and eviction list, returns its payload region to the shared allocator, and updates cache usage.
Removing the victim
before reclaiming its payload ensures that reclaimed space cannot be mistaken for a reusable KV cache block.

\vspace{-0.3cm}
\section{Evaluation}
\label{sec:evaluation}

\begin{figure*}[t]
    \centering
    \begin{minipage}[t]{0.95\textwidth}
        \begin{minipage}[t]{0.33\linewidth}
            \centering
            \includegraphics[width=\linewidth]{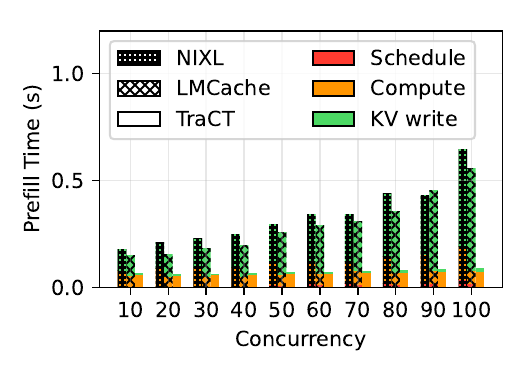}
            \caption{ShareGPT prefill time.
            }
            \label{fig:eval-breakdown}
        \end{minipage}
        \hfill
        \begin{minipage}[t]{0.32\linewidth}
            \centering
            \includegraphics[width=\linewidth]{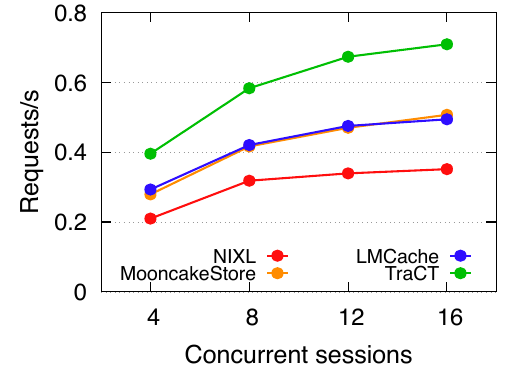}
            \caption{Agentic
            request throughput.
            }
            \label{fig:eval-agent-thr}
        \end{minipage}
        \hfill
        \begin{minipage}[t]{0.32\linewidth}
            \centering
            \includegraphics[width=\linewidth]{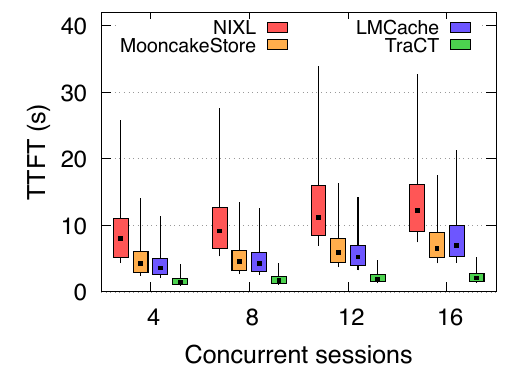}
            \caption{Agentic 
            TTFT.}
            \label{fig:eval-agent-ttft}
        \end{minipage}

    \end{minipage}
    \vspace{-0.3cm}
\end{figure*}

\subsection{Evaluation Setup}
\label{sec:eval-setup}
Our evaluations are performed on two setups.
The first setup consists of one prefill worker and one decoding worker (1P1D) and
is used for the ShareGPT multi-turn workload~\cite{sharegpt.web} (Sections~\ref{sec:eval-e2e}--\ref{sec:eval-breakdown}).
Using two servers, Server~1 runs the benchmark client and decoding worker, while Server~2 runs only the prefill worker.
The second involves four servers that share the same CXL device.
Among the available options, we adopted the 2P2D setup because it supports evaluating a shared KV cache pool with multiple producers and consumers. We apply this setup to the agentic traces from mini-SWE-agent~\cite{sweagent.nips24} (Section~\ref{sec:eval-agent}).

\noindent\textbf{Hardware.}
Each server is equipped with an NVIDIA A6000 GPU (48~GB GDDR), 512~GB of host DRAM, and a 100~Gbps Mellanox MT2892 NIC for RDMA.
For the CXL experiments, we use a 128~GB Niagara~2.0 CXL Type-3 memory expander~\cite{niagara.web}.
Niagara~2.0 provides byte-addressable shared memory via CXL.mem, but no cross-host cache coherence or atomic operations, matching the non-coherent CXL model targeted by {\sys}.
In our setup, it provides 640~ns access latency and 10.1~GB/s bandwidth, measured 
from the CPU
with Intel MLC~\cite{intelmlc.web}.
In each experiment, we configure {\sys}'s KV cache capacity to match LMCache's aggregate prefix-cache capacity.

\noindent\textbf{Software.}
We deploy Dynamo v0.5.0 with vLLM v0.10.1.1 and evaluate four configurations: NIXL/UCX~\cite{nixl.github, shamis2015ucx} (NIXL v0.4.1), LMCache~\cite{lmcache.arxiv25} (v0.4.6), MooncakeStore~\cite{mooncake.fast25} (transfer engine v0.3.5), and {\sys}.

NIXL/UCX serves as the no-prefix-reuse baseline, transferring KV cache tensors through NIXL over UCX without caching.
In this deployment NIXL stages transfers through host memory rather than issuing GPU-direct transfers, so these results do not establish the margin against a GPU-direct configuration.
LMCache serves as a DRAM-resident KV cache baseline, using a 64~GB prefix cache in %
each prefill worker's
host DRAM, providing 64~GB of aggregate LMCache capacity in 1P1D and 128~GB in 2P2D.
On a cache hit the prefill worker serves KV cache blocks from local DRAM, but must still transfer them to the decoding worker via NIXL.
MooncakeStore serves as a disaggregated-store baseline holding its KV cache outside the producing worker, and likewise moves cached blocks to the consumer before decoding begins.
{\sys} stores KV cache blocks in a CXL memory pool shared by prefill and decode workers.

Which systems we compare follows from the topology.
The 1P1D experiments compare NIXL/UCX, LMCache, and {\sys}.
We evaluate MooncakeStore in the 2P2D experiments to examine shared-tier behavior with multiple prefill workers.
The 2P2D experiments compare all four configurations\footnote{
Note that we could not perform a direct quantitative comparison with Beluga~\cite{beluga.sigmod26} as its source code is not publicly available.}.
To isolate KV cache transfer cost and compare CXL-based caching ({\sys}) with DRAM-based caching (LMCache, 
MooncakeStore),
GPU prefix caching is disabled in all experiments.
All evaluations use the DeepSeek-R1-Distill-Llama-8B model.

The frontend router does not track the contents of any external KV cache tier: the runtime exposes no mechanism for a cache tier to publish into the router's prefix index.
Routing therefore proceeds on load alone in every configuration.
The common routing policy does not ensure equal effects on worker-local and shared caches.
Across both topologies every system under comparison 
replays byte-identical request traces.
We verified trace identity across arms rather than assuming it, since prompt depth dominates TTFT in these workloads.

\vspace{-0.3cm}
\subsection{LLM Inference Performance}
\label{sec:eval-e2e}

We evaluate end-to-end performance 
in the 1P1D setup
on a ShareGPT multi-turn conversation workload~\cite{sharegpt.web} using a fixed pool of 500 conversations
while varying the number of concurrent sessions 
from 10 to 100.
We measure goodput as the rate of requests meeting 
the service level objectives (SLOs)
of TTFT~$\leq$~400~ms and ITL~$\leq$~100~ms.
These thresholds follow common targets for interactive LLM serving: prior work targets sub-500~ms response initiation, and 100~ms ITL corresponds to roughly 10~tokens/s, comfortably above average human reading speed~\cite{distserve.osdi24}.
TTFT captures prefill latency, including prefill computation and prefill-to-decode KV cache transfer, while ITL captures decode latency.

Figure~\ref{fig:eval-latency-boxplot-itl} shows that mean ITL is similar across all three systems at every concurrency level.
The means stay within 11\% of one another and below 100~ms throughout; at 100 concurrent sessions, they are 47.6, 44.6, and 45.4~ms for {\sys}, LMCache, and NIXL, respectively.
This is 
consistent with a decode-bound workload, since
neither prefix caching nor KV cache transfer changes the decode path.
Request throughput is likewise close, differing by at most 12\% at any concurrency level and by under 3\% at 100 concurrent sessions (5.45, 5.61, and 5.52~req/s), as shown by the dashed lines in
Figure~\ref{fig:eval-aiperf-thr}.
Figure~\ref{fig:eval-aiperf-thr} shows that {\sys} achieves the highest goodput, represented by the solid lines, across all concurrency levels, reaching about 4~req/s at 100 concurrent sessions, or $1.9\times$ LMCache's goodput.
We observe that despite similar raw throughput, {\sys} completes more requests per second within both SLOs.
In multi-turn workloads, KV cache blocks from prior turns accumulate in shared CXL memory and can be fetched into GPU memory by any worker without retransmission from the producer.

The three systems separate on
TTFT as shown in Figure~\ref{fig:eval-latency-boxplot-ttft}.
At 10 concurrent sessions {\sys}'s mean TTFT is 203~ms against 237~ms for LMCache and 283~ms for NIXL, and the margin widens under load.
At 100 concurrent sessions {\sys} reaches 422~ms, while LMCache and NIXL reach 1,086~ms and 894~ms, a $2.6\times$ and $2.1\times$ difference, respectively.
At the same 100 concurrent sessions, {\sys}'s P99 TTFT is 1.61~s versus 4.86~s for LMCache, a $3.0\times$ reduction.
LMCache lowers TTFT at low concurrency by serving prefix-cache hits from local DRAM, but all KV cache blocks must still be sent to the decoding worker over the network.
The two baselines do not maintain a consistent ordering between themselves: LMCache's mean TTFT is the lower of the two up to 80 concurrent sessions and the higher at 90 and 100.
{\sys}'s median TTFT never crosses the 400~ms reference over the entire sweep, peaking at 304~ms, whereas NIXL crosses it at 60 concurrent sessions and LMCache at 80.

\begin{figure*}[t]
    \begin{minipage}[t]{0.95\textwidth}
        \centering
        \begin{subfigure}[t]{0.32\linewidth}
            \centering
            \includegraphics[width=\linewidth]{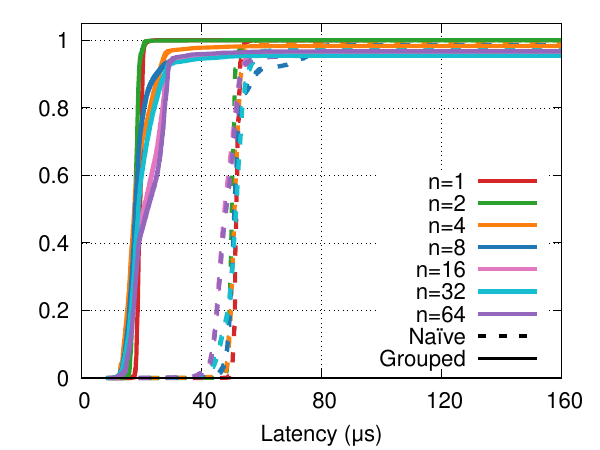}
            \caption{1-lock, $n$ threads per node.}
            \label{fig:eval-lock-latency1}
        \end{subfigure}
        \hfill
        \begin{subfigure}[t]{0.32\linewidth}
            \centering
            \includegraphics[width=\linewidth]{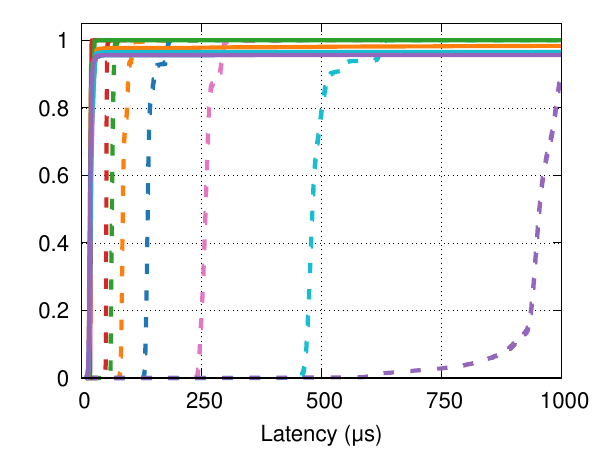}
            \caption{$n$-lock, $n$ threads per node.}
            \label{fig:eval-lock-latency2}
        \end{subfigure}
        \hfill
        \begin{subfigure}[t]{0.32\linewidth}
            \centering
            \includegraphics[width=\linewidth]{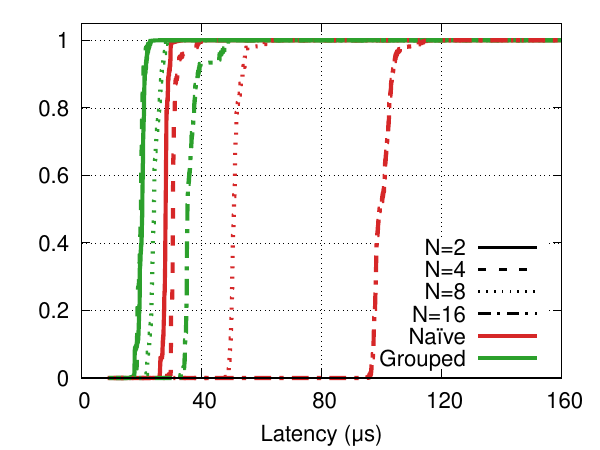}
            \caption{1-lock, $N$ logical nodes.}
            \label{fig:eval-lock-latency-multinode}
        \end{subfigure}
        \caption{
        Lock acquisition latency CDF.
        }

        \label{fig:eval-lock-lat-cdf}
    \end{minipage}
    \vspace{-0.3cm}
\end{figure*}

\vspace{-0.2cm}
\subsection{TTFT Performance Breakdown
}
\label{sec:eval-breakdown}

To 
examine
{\sys}'s TTFT advantage in Section~\ref{sec:eval-e2e}, we break median prefill latency into three phases: (1)~\textit{Schedule}, from request submission to GPU memory allocation; (2)~\textit{Compute}, covering prefix-cache KV cache reads and prefill computation; and (3)~\textit{KV cache write}, from prefill completion until the KV cache blocks become visible to the decoding worker.
This breakdown complements the client-side TTFT results in Section~\ref{sec:eval-e2e} by showing prefill-worker processing as concurrency increases.

In our evaluated configuration, NIXL recomputes prefixes, whereas LMCache and {\sys} reuse cached blocks.
At 100 concurrent sessions, NIXL reaches a median compute time of 152~ms, while LMCache and {\sys} reach 61.7~ms and 70.3~ms, a $2.46\times$ and $2.16\times$ difference, respectively.
The largest differences in Figure~\ref{fig:eval-breakdown} occur in the \textit{KV cache write} time.
At 100 concurrent sessions, the KV cache write time is 0.015~s for {\sys}, 0.453~s for NIXL, and 0.474~s for LMCache.

In our evaluated LMCache configuration, KV cache insertion into local DRAM is synchronous and precedes the NIXL handoff.
{\sys} 
avoids the overhead by writing
KV cache blocks directly to CXL shared memory via GPU--CXL DMA.
{\sys} performs publication through its asynchronous transfer workers.
This lets independent prefill and decode work proceed while publication is pending, although requests that need the new blocks must still wait for publication.
Also, {\sys} achieves a 63\% prefix-cache hit rate on ShareGPT and reduces KV cache write traffic by publishing only missed blocks.
A single publication serves both KV cache handoff and prefix-cache insertion.

\vspace{-0.3cm}
\subsection{Agentic Workload at Rack Scale}
\label{sec:eval-agent}

We now use the 2P2D setup to evaluate TTFT and request throughput for agentic sessions with growing contexts and multiple prefill and decode workers.
Unlike LMCache's worker-local caches, MooncakeStore provides a shared KV cache pool, allowing us to compare its network-based access path with {\sys}'s CXL-based access path at the same aggregate cache capacity.
Across the 32 sessions, full-context prompts grow from an average of 1.4K~tokens at the first turn to 19.9K~tokens at the final turn, averaging 14.6K~tokens across all requests and reaching a maximum of 65K~tokens.
We sweep concurrency from 4 to 16 concurrent sessions.

As goodput is generally not considered for agentic workloads, we use request throughput as the primary performance metric along
with TTFT that measures the time to the first output token in each turn.
Figure~\ref{fig:eval-agent-thr} shows that {\sys} achieves $1.4$ times the throughput of each caching baseline with 16 concurrent sessions.

Figure~\ref{fig:eval-agent-ttft} shows the TTFT results.
While TTFT increases as concurrency grows, {\sys} has the lowest mean TTFT at every concurrency level, between $2.4\times$ and $3.3\times$ lower than LMCache and MooncakeStore across the sweep.
In absolute terms, the time gap to LMCache increases from 2.2\,s with 4 concurrent sessions to 4.8\,s with 16 sessions.
At 16 concurrent sessions, MooncakeStore's mean TTFT is $5.9\%$ lower than LMCache's.
In our evaluated configuration, LMCache caches blocks in the producing worker's local DRAM and transfers them to the decoding worker through NIXL.
MooncakeStore makes cached blocks available across workers through a shared store, but fetching remotely stored blocks still requires network transfer.
{\sys}'s lower TTFT is consistent with the same design benefit discussed for the 1P1D ShareGPT experiment in Section~\ref{sec:eval-breakdown}, that is, a single publication to shared CXL memory serves both KV cache handoff and cache insertion.
The decoding worker fetches these blocks into GPU memory, while retained prefixes require no re-publication by the producer.
At 16 concurrent sessions, {\sys}'s mean TTFT is $3.1\times$ lower than MooncakeStore's.
From 4 to 16 concurrent sessions, mean TTFT increases by approximately $1.5\times$ for NIXL, MooncakeStore, and {\sys}, and $1.9\times$ for LMCache, with {\sys} and MooncakeStore showing similar relative TTFT growth.
These results show that {\sys}'s advantage persists against a network-backed shared KV cache pool in the evaluated multi-worker agentic setting.

\vspace{-0.3cm}
\subsection{%
Lock Management Overhead
}
\label{sec:eval-lock}

Although the results presented are promising, they were obtained on a limited testbed.
In this section, we discuss the implications of scaling {\sys} to a full-rack system.
To characterize the coordination overhead of {\sys}'s shared memory runtime, we measure lock acquisition latency under varying contention, lock counts, and logical-node counts.

\noindent\textbf{Two-Tiered Lock:}
Here, we evaluate lock acquisition latency as load increases.
Specifically, we evaluate the two-tiered lock design under two contention scenarios in a 2-node configuration, with up to 64 threads per node.
The benchmark measures raw lock acquisition latency to isolate the cost of the lock mechanism itself, directly stressing the polling and flush overheads of the lock manager described in Section~\ref{sec:mutual-exclusion}.

As a baseline, we implement a simple but naïve two-tiered lock design that allocates one lock structure per logical lock, with each structure containing $N$ per-node state slots, each of which can be \textsc{Idle}, \textsc{Waiting}, or \textsc{Granted}.
Under this design, the manager must repeatedly poll and flush the cacheline of every slot to observe up-to-date lock state.
For $L$ locks and $N$ nodes, this requires $O(N \cdot L)$ cacheline flushes per polling round.
The space overhead is also substantial: each lock consumes $(1{+}N)$ cachelines, consisting of one cacheline for metadata (storing the lock identifier, allocation status, current holder, and the round-robin counter used for fairness) and one cacheline per node for its per-node state slot.
As the number of locks grows, both the metadata footprint and the polling cost increase linearly.
We compare our grouped lock design against this naïve design to validate the $O(N)$ vs.\ $O(N \cdot L)$ flush cost analysis and to show that the grouped design eliminates latency growth as the number of locks and threads increases.

Figure~\ref{fig:eval-lock-lat-cdf} shows the lock acquisition latency CDFs for both designs.
In the single lock scenario (Figure~\ref{fig:eval-lock-latency1}), $n$ threads per node contend for a single shared lock ($L{=}1$).
Even at $L{=}1$, the grouped design exhibits lower latency than the naïve design across all thread counts.
Both designs incur $O(N)$ flushes when $L{=}1$, but the naïve manager must examine each per-node slot individually through state transitions (\textsc{Idle}$\to$\textsc{Waiting}$\to$\textsc{Granted}), whereas the grouped manager processes all slots using bitwise operations.
This difference in per-round handling cost leads to higher baseline latency in the naïve design even when only a single lock is present.

The scalability gap becomes much more pronounced in the $n$-lock scenario (Figure~\ref{fig:eval-lock-latency2}), which directly exercises the $O(N \cdot L)$ cost predicted by the design analysis.
Each node runs $n$ threads, where thread~$i$ on one node forms a pair with thread~$i$ on the other node, and each pair contends for its own dedicated lock ($n$ locks total, $L{=}n$).
The naïve design exhibits latency that grows linearly with $n$: at $n{=}64$, the tail exceeds 750~$\mu$s, confirming the $O(N \cdot L) = O(N \cdot n)$ cost model.
In contrast, the grouped design maintains stable latency well below 100~$\mu$s across all thread counts, validating that its bitmap-based manager reduces the flush cost to $O(N)$ regardless of $L$.

\noindent\textbf{Cache Coherence:}
Although {\sys}'s two-tiered lock successfully reduces the flush overhead from $O(N \cdot L)$ to $O(N)$, the number of nodes $N$ itself remains a scalability concern.
Modern AI inference racks are power-constrained: a single rack-scale system such as the NVIDIA GB200 NVL72 houses 18 compute nodes at up to 120~kW~\cite{nvidia-gb200-nvl72}.
The two-tiered lock must therefore provide proper scalability as $N$ grows within this rack-scale range.

This microbenchmark uses two physical servers and varies the number of logical nodes $N$ to characterize the lock manager's polling overhead.
This faithfully models the lock manager's $O(N)$ search space, as the manager must flush one cacheline pair per node per polling iteration regardless of whether the nodes are physical or logical.
Note that this differs from Figures~\ref{fig:eval-lock-latency1} and~\ref{fig:eval-lock-latency2}: there, additional threads are filtered by the \textit{local\_lock} before reaching the global manager, so thread count does not affect its polling overhead. 
However, increasing $N$ directly expands the search space the manager must flush per iteration.

Figure~\ref{fig:eval-lock-latency-multinode} shows lock acquisition latency as $N$ increases from 2 to 16 nodes, with only one thread in total acquiring a lock in isolation to measure the lock manager's overhead.
The remaining $O(N)$ cost is attributable to the cacheline flush overhead imposed by the lock-free {\swpc} rule: upon each lock management iteration, the manager flushes one cacheline pair per logical node to ensure cross-node visibility of lock state updates.
The naïve design exposes this growth directly, with average latency increasing from $\sim$20~$\mu$s at $N{=}2$ to approximately 100~$\mu$s at $N{=}16$.
The grouped design, by contrast, maintains stable latency well below 40~$\mu$s across all tested node counts by accelerating the procedure using bitwise operations and minimizing the number of cachelines that must be flushed per polling iteration.
This shows that {\sys}'s two-tiered lock scales to rack-size deployments even as $N$ approaches the upper bound of a production AI inference rack.

\vspace{-0.3cm}
\section{Related Work}
\label{sec:related}

\noindent\textbf{Disaggregated LLM Inference.}
Recent LLM serving systems separate the compute intensive prefill phase from the latency critical decode phase.
Splitwise, DistServe, Preble, and Dynamo explore this design through partitioning, provisioning, scheduling, and production integration, respectively~\cite{splitwise.isca24, distserve.osdi24, preble.iclr25, dynamo.github}.
However, 
they all
treat KV cache transfer as a network operation, typically over RDMA using substrates such as UCX and NIXL~\cite{shamis2015ucx, nixl.github}.
{\sys} instead replaces this network path with CXL shared memory.
Chunked prefill, as used in Sarathi-Serve, interleaves prefill and decode work on colocated workers~\cite{sarathi.osdi24}.
Llumnix~\cite{llumnix.osdi24} dynamically reschedules running requests through live migration, while LoongServe~\cite{loongserve.sosp24} uses elastic sequence parallelism to adapt resource allocation while reducing KV cache migration overhead.
These systems optimize runtime scheduling and parallelism, whereas {\sys} focuses on unifying KV cache handoff and persistent prefix reuse through CXL shared memory.

\noindent\textbf{Multi-tier KV Cache.}
LMCache/CacheBlend and Mooncake extend KV cache reuse across workers, servers, and storage tiers~\cite{cacheblend.eurosys25, lmcache.arxiv25, mooncake.fast25}.
These systems demonstrate the value of shared KV cache storage, but 
still place the KV cache behind a storage or network stack.
In contrast, {\sys} places the KV cache directly in CXL shared memory, using the same substrate for both KV cache transfer and prefix-aware reuse.

\noindent\textbf{CXL-based Memory Systems and Shared Memory.}
Prior work has explored CXL Type-3 memory as a shared-memory substrate across hosts~\cite{cxlshm.sosp23, tigon.osdi25, cMPI.sc25, beluga.sigmod26, oasis.sosp25, cxlsync.memsys24, megalon.osdi26}.
These studies show that CXL shared memory is practical for cross-host communication and data sharing, but often assume hardware support such as compare-and-swap, rely on limited coherent regions, or use centralized control paths.
In contrast, {\sys} treats non-coherent CXL memory itself as the shared KV cache substrate and builds synchronization, coherence, and object management entirely in software, without assuming cross-host atomics, full-device coherence, or centralized metadata handling.

Beluga~\cite{beluga.sigmod26} also supports prefix reuse and prefill-to-decode handoff through a shared CXL pool.
Beluga processes metadata requests at a metadata server via CXL shared memory RPC, whereas {\sys}'s workers operate directly on shared metadata under locks granted by a designated lock manager.

Finally, we acknowledge that offset-based pointers and hierarchical locking are established techniques~\cite{boost.interprocess, pmdk.libpmemobj, mnemosyne.asplos11, cohort.ppopp12, hmcs.ppopp15, hmcst.ppopp17}.
Our contribution, however, is their integration with software managed visibility into a CXL shared memory runtime that supports client-side critical sections, KV cache handoff, and persistent prefix reuse.

\section{Conclusion}
\label{sec:conclusion}

This paper presented {\sys}, a rack-scale LLM serving system that replaces network-based KV cache transfer with CXL shared memory, allowing prefill and decode workers to exchange KV cache blocks through direct GPU--CXL DMA.
To support this design on today's non-coherent CXL Type-3 devices, {\sys} introduces a two-tiered inter-node lock, a software managed coherence and visibility discipline, and shared memory allocation and object directory mechanisms for portable cross-node data sharing.
Implemented in the Dynamo--vLLM runtime and evaluated on real CXL hardware, {\sys} reduces TTFT and improves 
ShareGPT goodput and agentic request throughput
over 
the evaluated caching baselines.
Overall, our results demonstrate that CXL shared memory is a practical, high-performance substrate for rack-scale disaggregated LLM serving.

\newpage
\bibliographystyle{ACM-Reference-Format}
\bibliography{arxiv-candidate/cite}

\end{document}